\documentclass[sn-mathphys,Numbered]{sn-jnl}
\usepackage{graphicx}
\usepackage{float}
\usepackage{multirow}%
\usepackage{amsmath,amssymb,amsfonts}
\usepackage{amsthm}
\usepackage{mathrsfs}
\usepackage[title]{appendix}
\usepackage{xcolor}
\usepackage{textcomp}
\usepackage{manyfoot}%
\usepackage{booktabs}%
\usepackage{algorithm}
\usepackage{mathtools}
\usepackage{algorithmicx}%
\usepackage{algpseudocode}%
\usepackage{listings}%
\usepackage{lmodern}
\usepackage[capitalize]{cleveref}
\usepackage{anyfontsize}
\usepackage{hyperref}
\usepackage{cleveref}
\usepackage{mathtools}
\usepackage{subcaption}
\usepackage[utf8]{inputenc}

\begin{document}

\title{Novel Exact Solutions to the Klein–Gordon Equation in Kiselev Black Hole with Three Matter Components}

\author[1]{David Senjaya} 
\email{davidsenjaya@protonmail.com} 
\affil[1]{Department of Physics, Faculty of Science, Mahidol University, Bangkok 10400, Thailand}

\maketitle{}

\begin{abstract}

We investigate the dynamics of relativistic scalar fields in a four-dimensional, static, spherically symmetric Kiselev black hole spacetime surrounded by three matter components: dark matter, dust, and radiation. Starting from the covariant Klein--Gordon equation, we separate the angular and radial variables and obtain novel exact solutions to the radial equation in terms of confluent Heun functions. By imposing the polynomial condition, we determine the discrete spectrum of scalar quasibound states. We find that the dark-matter and dust parameters enhance the leading binding contribution, whereas the radiation parameter enters at next-to-leading order and partially offsets the resulting reduction in the energy levels. All three matter components also increase the magnitude of the negative imaginary part of the eigenfrequency, leading to faster decay of the scalar cloud. The leading imaginary contribution remains negative, indicating that the quasibound states decay through absorption at the event horizon, with no black hole-bomb instability in the regime considered. Finally, we investigate Hawking radiation using the Damour--Ruffini method and show that, in the small-parameter regime, all three matter components lower the Hawking temperature relative to the Schwarzschild case.
\end{abstract}

\section{Introduction}
Black holes occupy a central place in modern gravitational physics, providing a natural setting in which to investigate the strong-field predictions of general relativity. Since the discovery of the Schwarzschild solution in 1916, a wide range of black hole geometries has been developed to describe systems with different matter contents, charges, angular momenta, and asymptotic properties. Of particular interest are black holes surrounded by external matter distributions, since the presence of surrounding fields and fluids can modify the spacetime geometry and, consequently, the motion and propagation of particles and fields. Such configurations provide a useful framework for examining how environmental effects influence black hole horizons, gravitational potentials, and observable phenomena \cite{ref1,ref2,ref3,ref4}.

Among the available models of black holes surrounded by matter, the Kiselev solution provides a particularly useful framework for describing static, spherically symmetric spacetimes containing surrounding fluid distributions \cite{Kiselev_2003}. In this construction, the matter source is characterized by an anisotropic energy-momentum tensor with a prescribed equation-of-state parameter. The resulting metric retains spherical symmetry while allowing the surrounding matter to modify its radial structure. Depending on the equation of state, the additional contribution to the metric function takes a distinct power-law form. This makes the Kiselev geometry suitable for investigating the effects of different environmental components within a common analytical framework. Its horizon structure, geodesic motion, thermodynamic properties, and observational signatures have therefore attracted considerable attention \cite{ref5,ref6,ref7,ref8,ref9}.

An important feature of the Kiselev framework is that contributions from different fluid components can be incorporated through a superposition of power-law terms. In particular, a combination of dark matter, dust, and radiation leads to a metric in which each component modifies the geometry in a different way. The dark-matter contribution appears as a constant term in the metric function, while dust and radiation contribute terms proportional to $1/r$ and $1/r^2$, respectively. The resulting spacetime therefore provides a simple setting in which to examine the combined influence of three distinct matter components on black hole physics. In the absence of these contributions, the geometry reduces continuously to the Schwarzschild solution. This allows the effects of the surrounding fluids to be identified by comparison with the standard vacuum black hole.

A useful way to probe the geometry of such a spacetime is through the propagation of relativistic scalar fields. In particular, a massive scalar field can form quasibound states outside a black hole through the interplay between gravitational attraction and the effective potential generated by its mass. This configuration is commonly referred to as a gravitational atom. Its quasibound states are characterized by complex eigenfrequencies: the real part determines the binding energy, whereas the imaginary part describes the decay or growth of the scalar cloud. For a static black hole and a neutral scalar field, the absence of rotational or electromagnetic energy-extraction mechanisms generally leads to damped configurations, with the scalar field eventually being absorbed by the event horizon. Studying these states therefore provides a way to investigate how the surrounding matter affects the binding and stability of scalar clouds.

The study of black hole spectra has also received considerable attention in connection with analogue gravity and condensed-matter systems. Following Unruh's seminal proposal, various laboratory systems have been developed to reproduce aspects of wave propagation in curved spacetime. These include Bose--Einstein condensates, electromagnetic waveguides, graphene-based systems, optical and sonic black holes, and ion-ring configurations \cite{Mathie,Visser,Unruh1,Kandemir,Mann}. In particular, optical black holes demonstrate how wave propagation in suitably engineered media can reproduce characteristic features of black hole horizons \cite{Leon}. Such developments have further motivated the investigation of black holes as spectroscopic systems, whose characteristic modes encode information about the underlying geometry and its physical environment.

Despite this interest, obtaining analytical expressions for black hole spectra remains challenging. The main difficulty is the radial Klein--Gordon equation, which generally does not admit closed-form solutions for arbitrary spacetime geometries. Consequently, quasibound-state frequencies are commonly investigated using numerical and semi-analytical methods, including the Wentzel--Kramers--Brillouin approximation, the asymptotic iteration method, and continued-fraction techniques. Nevertheless, for certain highly symmetric backgrounds, the radial equation can be transformed into a confluent or general Heun equation. In these cases, exact solutions can be constructed in terms of Heun functions, and suitable polynomial conditions can yield discrete spectral relations. Such analytical approaches have been applied to various black hole geometries, including static dilatonic black holes \cite{Yang}, static black holes in Einstein--Gauss--Bonnet gravity \cite{100}, Kerr--Newman black holes \cite{vier21,Senjaya:2025pyv}, Lense--Thirring black holes \cite{Senjaya:2023qyt,Senjaya3}, static black holes in $f(R)$ gravity \cite{senjaya4}, Ernst black holes \cite{senjaya5}, static black holes in Einstein--Maxwell--dilaton--axion theory \cite{Senjaya:2024uqg,Senjaya:2025bbp,Senjaya:2024gpb}, optical black hole analogues \cite{Senjaya:2024xqm,Senjaya:2025wgy}, Einstein--Bumblebee black holes \cite{Senjaya:2024blm,Senjaya:2025cgk}, Kerr--Einstein--Yang--Mills--Higgs black holes \cite{Senjaya:2024gfh}, and dyonic Kerr--Sen black holes \cite{Senjaya:2024gpb}.

In this work, we investigate the propagation of massive and massless relativistic scalar fields in a static, spherically symmetric Kiselev black hole spacetime surrounded by dark matter, dust, and radiation. Starting from the covariant Klein--Gordon equation, we separate the temporal, angular, and radial variables and obtain exact radial solutions in terms of confluent Heun functions. For massive scalar fields, we impose the polynomial condition to determine the discrete spectrum of quasibound states and examine how each matter component affects their binding energy and decay rate. In particular, we analyze the conditions under which the imaginary part of the eigenfrequency remains negative and determine the implications for the stability of the resulting gravitational atom. We also use the near-horizon behavior of the scalar field solutions to investigate Hawking radiation through the Damour--Ruffini method and derive the corresponding Hawking temperature. This allows us to examine how the three surrounding matter components modify the thermal properties of the black hole. By treating quasibound states and Hawking radiation within the same analytical framework, our study provides a systematic account of the influence of dark matter, dust, and radiation on scalar field dynamics in Kiselev black hole spacetime.

\section{The Kiselev Black Hole}\label{skyrme}
The Kiselev solution describes a static, spherically symmetric black hole surrounded by an anisotropic fluid. The presence of this surrounding matter modifies the Schwarzschild geometry through an additional contribution to the metric function. The line element of the static black hole is given by \cite{Kiselev_2003,Khodadi:2021mct}
\begin{equation}
ds^2=-f(r)dt^2+\frac{dr^2}{f(r)}
+r^2d\theta^2+r^2\sin^2\theta\,d\phi^2,
\label{eq:kiselev_metric}
\end{equation}
where
\begin{equation}
f(r)=1-\frac{2M}{r}
-\frac{\alpha}{r^{3w+1}},
\label{eq:kiselev_function}
\end{equation}
where, $M$ is the black hole mass, $\alpha$ is a constant associated with the surrounding fluid, and $w$ is its equation-of-state parameter. The Schwarzschild solution is recovered when $\alpha=0$. In this work, we consider three values of $w$, corresponding to radiation ($w=1/3$), dust ($w=0$), and dark matter ($w=-1/3$). The corresponding metric functions are
\begin{equation}
f(r)=
\begin{cases}
1-\dfrac{2M}{r}-\dfrac{\alpha}{r^2},
& w=\dfrac{1}{3},\\[8pt]
1-\dfrac{2M+\alpha}{r},
& w=0,\\[8pt]
1-\dfrac{2M}{r}-\alpha,
& w=-\dfrac{1}{3}.
\end{cases}
\label{eq:kiselev_cases}
\end{equation}

The horizon structure of each configuration follows from the condition $f(r_H)=0$. For radiation ($w=1/3$), the horizon equation reads
\begin{equation}
r_H^2-2Mr_H-\alpha=0,
\end{equation}
with solutions $r_{\pm}=M\pm\sqrt{M^2+\alpha}$. Since $M>0$ and $\alpha>0$, the positive root gives the event horizon, $r_H=M+\sqrt{M^2+\alpha}$, while the negative root does not correspond to a physical horizon since the radial coordinate is restricted to $r>0$. The event horizon therefore increases with $\alpha$ relative to the Schwarzschild value $r_H=2M$.

For dust ($w=0$), the metric function becomes
\begin{equation}
f(r)=1-\frac{2M+\alpha}{r}.
\end{equation}
The horizon is located at $r_H=2M+\alpha$, provided that $2M+\alpha>0$. In this case, the dust contribution enters through the same radial dependence as the Schwarzschild mass term. The metric can therefore be expressed in terms of an effective mass $M_{\mathrm{eff}}=M+\alpha/2$, and the horizon radius increases with $\alpha$ for positive $\alpha$.

For dark matter ($w=-1/3$), the metric function takes the form
\begin{equation}
f(r)=1-\alpha-\frac{2M}{r}.
\end{equation}
The corresponding horizon is $r_H=\frac{2M}{1-\alpha}$. In particular, for $0<\alpha<1$, the horizon radius increases with $\alpha$. Unlike the radiation and dust configurations, this case has a nonvanishing asymptotic contribution from the surrounding matter, such that
\begin{equation}
\lim_{r\rightarrow\infty}f(r)=1-\alpha.
\end{equation}
Thus, the dark matter parameter affects not only the horizon radius but also the asymptotic behavior of the spacetime.

In all three cases, setting $\alpha=0$ recovers the Schwarzschild metric and its event horizon, $r_H=2M$. The distinct forms of the metric functions provide a basis for examining how radiation, dust, and dark matter affect the properties of the black hole.

More generally, the contributions from multiple surrounding fluid components can be incorporated through a superposition of power-law terms \cite{Kiselev_2003}. The metric function then takes the form
\begin{equation}
f(r)=1-\frac{2M}{r}
-\sum_i\frac{\alpha_i}{r^{1+3w_i}},
\label{eq:general_kiselev_metric}
\end{equation}
where $\alpha_i$ characterizes the contribution of the $i$th fluid component and $w_i$ is its equation-of-state parameter. This expression allows different matter components to coexist within the same spacetime. In particular, including radiation ($w_{\rm Rad}=1/3$), dust ($w_{\rm Dust}=0$), and dark matter ($w_{\rm DM}=-1/3$), we obtain
\begin{equation}
f(r)=1-\alpha_{\rm DM}
-\frac{r_s+\alpha_{\rm Dust}}{r}
-\frac{\alpha_{\rm Rad}}{r^2},
\label{eq:combined_metric_function}
\end{equation}
where $r_s=2M$. The horizon radii are obtained by imposing $f(r_H)=0$, which gives
\begin{equation}
(1-\alpha_{\rm DM})r_H^2
-(r_s+\alpha_{\rm Dust})r_H
-\alpha_{\rm Rad}=0.
\end{equation}

Consequently, the two roots are
\begin{equation}
r_{\pm}=
\frac{r_s+\alpha_{\rm Dust}
\pm\sqrt{(r_s+\alpha_{\rm Dust})^2
+4(1-\alpha_{\rm DM})\alpha_{\rm Rad}}}
{2(1-\alpha_{\rm DM})},
\label{eq:combined_horizon_radii}
\end{equation}
and the metric function can be expressed as
\begin{equation}
f(r)=\frac{\Delta(r)}{r^2},\qquad\Delta(r)=(1-\alpha_{\rm DM})(r-r_+)(r-r_-).
\label{eq:Delta_definition}
\end{equation}

For $0\leq\alpha_{\rm DM}<1$, $\alpha_{\rm Rad}\geq 0$, and $\alpha_{\rm Dust}\geq 0$, one root is positive and the other is negative. Therefore, the spacetime possesses a single positive event horizon, located at $r_H=r_+$. For fixed values of the other parameters, increasing $\alpha_{\rm DM}$ enlarges the event horizon because it decreases the factor $1-\alpha_{\rm DM}$ in the denominator. Similarly, increasing $\alpha_{\rm Dust}$ increases the horizon radius through its contribution to the effective Schwarzschild radius. In contrast, increasing $\alpha_{\rm Rad}$ also increases the horizon radius through the square-root term. Thus, all three matter components shift the event horizon outward relative to the Schwarzschild radius. In the limit $\alpha_{\rm DM},\alpha_{\rm Dust},\alpha_{\rm Rad}\rightarrow0$, the horizon reduces to $r_H\longrightarrow r_s=2M$, as expected for the Schwarzschild black hole.

\section{Relativistic Scalar Field Dynamics}
The propagation of a massive scalar field in curved spacetime is governed by the covariant Klein--Gordon equation. In the framework of canonical quantization \cite{Deriglazov2017}, the four-momentum is promoted to the differential operator
\begin{equation}
\hat{p}_{\mu}=-i\hbar\nabla_{\mu}= -i\hbar \left( \partial_\mu + \frac{1}{2\sqrt {-g}}\, \partial_\mu\sqrt {-g} \right),
\end{equation}
where $\nabla_{\mu}$ denotes the spacetime covariant derivative. Accordingly, the Klein--Gordon equation for a neutral scalar field of mass $m$ takes the form
\begin{equation}
\left(-\hbar^2\nabla_{\mu}\nabla^{\mu}
+m^2c^2\right)\psi=0.
\label{eq:KG_covariant}
\end{equation}

To express this equation explicitly in a curved background, we first recall some useful properties of the covariant derivative. For a vector field $V^\nu$ and a scalar field $\phi$, the covariant derivatives are given by \cite{Bambi2018}
\begin{gather}
\nabla_{\mu}V^{\nu}
=\partial_{\mu}V^{\nu}
+\Gamma^{\nu}_{\mu\lambda}V^{\lambda},
\qquad
\nabla_{\mu}\phi=\partial_{\mu}\phi,
\qquad
\nabla_{\mu}g_{\alpha\beta}=0,
\end{gather}
where $\Gamma^{\nu}_{\mu\lambda}$ are the Christoffel symbols of the second kind and the last relation expresses the metric compatibility of the covariant derivative. A useful identity involving the contraction of the Christoffel symbols is
\begin{equation}
\Gamma^{\mu}_{\mu\lambda}
=\frac{1}{\sqrt{-g}}\,
\partial_{\lambda}\sqrt{-g},
\qquad
g=\det(g_{\alpha\beta}).
\end{equation}
Using these relations, the covariant d'Alembertian acting on a scalar field can be written in the compact form
\begin{equation}
\nabla_{\mu}\nabla^{\mu}\psi
=\frac{1}{\sqrt{-g}}\,
\partial_{\mu}\left(
\sqrt{-g}\,g^{\mu\nu}\partial_{\nu}\psi
\right).
\end{equation}
Consequently, Eq.~\eqref{eq:KG_covariant} becomes
\begin{equation}
\left[
-\frac{1}{\sqrt{-g}}
\partial_{\mu}\left(
\sqrt{-g}\,g^{\mu\nu}\partial_{\nu}
\right)
+\frac{m^2c^2}{\hbar^2}
\right]\psi=0.
\label{eq:KG}
\end{equation}

We now consider the propagation of the scalar field in a static, spherically symmetric black hole spacetime described by
\begin{equation}
ds^2=-\frac{\Delta(r)}{r^2}d(ct)^2
+\frac{r^2}{\Delta(r)}dr^2
+r^2d\theta^2
+r^2\sin^2\theta\,d\phi^2,
\label{eq:scalar_metric}
\end{equation}
where $\Delta(r)$ is a radial function characterizing the background geometry. For this metric, the determinant and the nonvanishing inverse metric components are
\begin{equation}
\sqrt{-g}=r^2\sin\theta,
\end{equation}
\begin{equation}
g^{tt}=-\frac{r^2}{\Delta(r)},
\qquad
g^{rr}=\frac{\Delta(r)}{r^2},
\qquad
g^{\theta\theta}=\frac{1}{r^2},
\qquad
g^{\phi\phi}=\frac{1}{r^2\sin^2\theta}.
\end{equation}
Substituting these expressions into Eq.~\eqref{eq:KG} and multiplying the resulting equation by $r^2$ yields
\begin{equation}
\bigg[
\frac{r^4}{\Delta}\partial_{ct}^2
-\partial_r\left(\Delta\partial_r\right)
-\frac{1}{\sin\theta}\partial_\theta
\left(\sin\theta\,\partial_\theta\right)
-\frac{1}{\sin^2\theta}\partial_\phi^2
+\frac{m^2c^2}{\hbar^2}r^2
\bigg]\psi=0.
\label{eq:KG_background}
\end{equation}
This equation describes the propagation of a neutral massive scalar field in the specified black hole geometry and provides the starting point for investigating its radial dynamics and quasibound states.

\subsection{Separation of Variables}

The static and spherical symmetries of the background spacetime allow the Klein--Gordon equation to be separated into temporal, radial, and angular contributions. In particular, the time-translation symmetry implies the existence of a conserved energy $E$, while the axial symmetry allows the azimuthal dependence to be characterized by an integer quantum number $m_l$. Following the standard separation procedure \cite{Dong2011}, we adopt the ansatz
\begin{equation}
\psi(t,r,\theta,\phi)
=e^{-i\frac{E}{\hbar c}ct}
e^{im_l\phi}
R(r)\Theta(\theta),
\label{eq:separation_ansatz}
\end{equation}
where $R(r)$ and $\Theta(\theta)$ describe the radial and polar dependence of the scalar field, respectively.

Substituting Eq.~\eqref{eq:separation_ansatz} into Eq.~\eqref{eq:KG_background}, we obtain
\begin{equation}
-\frac{1}{\Theta\sin\theta}
\frac{d}{d\theta}
\left(\sin\theta\frac{d\Theta}{d\theta}\right)
+\frac{m_l^2}{\sin^2\theta}
-\frac{1}{R}\frac{d}{dr}
\left(\Delta\frac{dR}{dr}\right)
-\frac{r^4E^2}{\hbar^2c^2\Delta}
+\frac{m^2c^2r^2}{\hbar^2}=0.
\label{eq:KG-separated}
\end{equation}
Since the angular and radial terms depend on independent coordinates, they must be equal to a separation constant. We denote this constant by $\Sigma_l^{m_l}$.

The angular sector is therefore governed by
\begin{equation}
\frac{1}{\sin\theta}\frac{d}{d\theta}
\left(\sin\theta\frac{d\Theta}{d\theta}\right)
-\frac{m_l^2}{\sin^2\theta}\Theta
=-\Sigma_l^{m_l}\Theta.
\label{eq:angular_equation}
\end{equation}
Regularity of the angular solutions at the poles requires
\begin{equation}
\Sigma_l^{m_l}=l(l+1),
\end{equation}
where $l=0,1,2,\ldots$ is the orbital angular momentum quantum number and $m_l$ is an integer satisfying $-l\leq m_l\leq l$. Equation~\eqref{eq:angular_equation} is the associated Legendre equation, whose solutions are the associated Legendre functions,
\begin{equation}
\Theta(\theta)=P_l^{m_l}(\cos\theta).
\end{equation}

For completeness, the associated Legendre functions with nonnegative integer order $m_l$ can be constructed using the Rodrigues formula \cite{NIST},
\begin{equation}
P_l^{m_l}(x)
=(-1)^{m_l}(1-x^2)^{m_l/2}
\frac{d^{m_l}}{dx^{m_l}}P_l(x),
\end{equation}
where $x=\cos\theta$ and
\begin{equation}
P_l(x)=\frac{1}{2^ll!}
\frac{d^l}{dx^l}(x^2-1)^l
\end{equation}
is the Legendre polynomial of degree $l$. For negative orders, the functions are defined through
\begin{equation}
P_l^{-m_l}(x)
=(-1)^{m_l}
\frac{(l-m_l)!}{(l+m_l)!}
P_l^{m_l}(x),
\qquad m_l\geq0.
\end{equation}

Combining the polar solution with the azimuthal dependence gives the spherical harmonics \cite{Bell2004},
\begin{equation}
Y_l^{m_l}(\theta,\phi)
=
\sqrt{
\frac{2l+1}{4\pi}
\frac{(l-m_l)!}{(l+m_l)!}
}
P_l^{m_l}(\cos\theta)e^{im_l\phi},
\label{eq:spherical_harmonics}
\end{equation}
for nonnegative $m_l$, with the negative-order harmonics defined by the standard relation
\begin{equation}
Y_l^{-m_l}=(-1)^{m_l}Y_l^{m_l*}.
\end{equation}
These functions form a complete orthonormal basis on the two-sphere and satisfy
\begin{equation}
\int_0^{2\pi}d\phi\int_0^\pi
Y_l^{m_l}(\theta,\phi)
Y_{l'}^{m_l'*}(\theta,\phi)
\sin\theta\,d\theta
=\delta_{ll'}\delta_{m_lm_l'}.
\label{eq:spherical_orthogonality}
\end{equation}

Having determined the angular eigenfunctions and their corresponding separation constant, we can now obtain the radial equation by substituting $\Sigma_l^{m_l}=l(l+1)$ into Eq.~\eqref{eq:KG-separated}. The resulting equation is
\begin{equation}
\frac{d}{dr}\left(\Delta\frac{dR}{dr}\right)
+\left[
\frac{r^4E^2}{\hbar^2c^2\Delta}
-\frac{m^2c^2r^2}{\hbar^2}
-l(l+1)
\right]R(r)=0.
\label{eq:radial}
\end{equation}

\subsection{Exact Radial Solution}

To obtain an exact analytical solution of the radial equation, we first rewrite the metric function in a factorized form involving the two horizon radii. This representation makes the singular structure of the radial equation explicit and facilitates its transformation into the confluent Heun equation. We write
\begin{equation}
\Delta = {(1-\alpha_{\rm DM})}(r-r_-)(r-r_+),
\qquad
\frac{\delta_r}{\Delta}
={(1-\alpha_{\rm DM})^{-1}}
\left[\frac{1}{r-r_+}-\frac{1}{r-r_-}\right],
\label{radialeq1}
\end{equation}
where $\delta_r\equiv r_+-r_-$. We also introduce the dimensionless frequency parameters
\begin{equation}
\omega=\frac{Er_s}{\hbar c},
\qquad
\omega_0=\frac{mc r_s}{\hbar},
\end{equation}
which encode the energy and mass of the scalar field, respectively.

Using these definitions, the radial equation \eqref{eq:radial} can be expressed explicitly as
\begin{multline}
\frac{d^2R}{dr^2}
+\left(\frac{1}{r-r_+}+\frac{1}{r-r_-}\right)\frac{dR}{dr}+\frac{1}{\delta_r^2}
\Bigg[
\left(\frac{1}{r-r_+}-\frac{1}{r-r_-}\right)^2
\left(\frac{\omega r^2}{r_s(1-\alpha_{\rm DM})}\right)^2\\
-\delta_r\left(\frac{1}{r-r_+}-\frac{1}{r-r_-}\right)
(1-\alpha_{\rm DM})^{-1}
\left(\frac{\omega_0^2r^2}{r_s^2}+\ell(\ell+1)\right)
\Bigg]R=0.
\label{radialmod}
\end{multline}
This form makes the singular points at the two horizon radii manifest.

We are interested in the exterior region $r_+\leq r<\infty$. To facilitate the analysis, we introduce the new radial coordinate
\begin{equation}
r-r_+=-\delta_r y,
\qquad
\frac{d}{dr}=-\frac{1}{\delta_r}\frac{d}{dy}.
\end{equation}
Consequently,
\begin{equation}
r-r_+=-\delta_r y,
\qquad
r-r_-=-\delta_r(y-1),
\end{equation}
and the exterior region is mapped onto $-\infty<y\leq0$. In terms of this coordinate, Eq. \eqref{radialmod} becomes
\begin{equation}
\frac{d^2R}{dy^2}
+\left(\frac{1}{y}+\frac{1}{y-1}\right)\frac{dR}{dy}
+\left[\mathcal{F}(y)+\mathcal{G}(y)\right]R=0.
\label{eq:radialinY}
\end{equation}
Here,
\begin{align}
\mathcal{F}(y)
&=
\left[
-\frac{1}{\delta_r}
\left(\frac{1}{y}-\frac{1}{y-1}\right)
\frac{\omega}{r_s}(1-\alpha_{\rm DM})^{-1}
(r_+-\delta_r y)^2
\right]^2,
\\
\mathcal{G}(y)
&=
(1-\alpha_{\rm DM})^{-1}
\left(\frac{1}{y}-\frac{1}{y-1}\right)
\left[
\frac{\omega_0^2}{r_s^2}(r_+-\delta_r y)^2
+\ell(\ell+1)
\right].
\end{align}
The two functions separate the energy-dependent contribution from the mass and angular-momentum terms.

To organize the rational functions in Eq. \eqref{eq:radialinY}, we introduce the constants
\begin{align}
K_1&=\frac{\omega r_+^2}{r_s}
(1-\alpha_{\rm DM})^{-1},
&
K_2&=\frac{\omega(r_-^2-\delta_r^2)}{r_s}
(1-\alpha_{\rm DM})^{-1},
\\
K_3&=\frac{\omega r_-^2}{r_s}
(1-\alpha_{\rm DM})^{-1},
&
K_4&=\frac{\omega(\delta_r^2-r_+^2)}{r_s}
(1-\alpha_{\rm DM})^{-1}.
\end{align}
In terms of these constants, the functions $\mathcal{F}(y)$ and $\mathcal{G}(y)$ can be written as
\begin{align}
\mathcal{F}(y)
&=\frac{\omega^2\delta_r^2}
{r_s^2(1-\alpha_{\rm DM})^2}
+\frac{K_1^2}{\delta_r^2y^2}
+\frac{K_3^2}{\delta_r^2(y-1)^2}
+\frac{2K_1K_2}{\delta_r^2y}
+\frac{2K_3K_4}{\delta_r^2(y-1)},
\\
\mathcal{G}(y)
&=
-\frac{\omega_0^2\delta_r^2}
{r_s^2(1-\alpha_{\rm DM})}
+\frac{\ell(\ell+1)+\frac{\omega_0^2r_+^2}{r_s^2}}
{(1-\alpha_{\rm DM})y}
-\frac{\ell(\ell+1)+\frac{\omega_0^2r_-^2}{r_s^2}}
{(1-\alpha_{\rm DM})(y-1)}.
\end{align}

The radial equation still contains a first-derivative term. We eliminate it by introducing the field redefinition
\begin{equation}
Y(y)=\sqrt{y(y-1)}\,R(y),
\end{equation}
which transforms Eq. \eqref{eq:radialinY} into the canonical form
\begin{equation}
\frac{d^2Y}{dy^2}+K(y)Y=0,
\end{equation}
where the function $K(y)$ is given by
\begin{align}
K(y)&=-\frac{1}{2}\frac{dp}{dy}-\frac{1}{4}p^2+q,
\\
p(y)&=\frac{1}{y}+\frac{1}{y-1},
\qquad
q(y)=\mathcal{F}(y)+\mathcal{G}(y).
\end{align}

Explicitly,
\begin{align}
q(y)
&=
-\frac{\delta_r^2}{r_s^2(1-\alpha_{\rm DM})}
\left[
\omega_0^2-\frac{\omega^2}{1-\alpha_{\rm DM}}
\right]
+\frac{K_1^2}{\delta_r^2y^2}
+\frac{K_3^2}{\delta_r^2(y-1)^2}
\nonumber\\
&\quad
+\frac{1}{\delta_r^2y}
\left[
2K_1K_2
+\frac{\delta_r^2}{1-\alpha_{\rm DM}}
\left(\ell(\ell+1)+\frac{\omega_0^2r_+^2}{r_s^2}\right)
\right]
\nonumber\\
&\quad
+\frac{1}{\delta_r^2(y-1)}
\left[
2K_3K_4
-\frac{\delta_r^2}{1-\alpha_{\rm DM}}
\left(\ell(\ell+1)+\frac{\omega_0^2r_-^2}{r_s^2}\right)
\right].
\end{align}

In this form, the radial equation can be mapped onto the standard confluent Heun equation (see Appendix \ref{AppendixA}). The corresponding parameter identification is
\begin{align}
y &= x, \\
\alpha_\pm
&= \pm 2\frac{\delta_r}{r_s}
\sqrt{
\omega_0^2{(1-\alpha_{\rm DM})^{-1}}
-\omega^2{(1-\alpha_{\rm DM})^{-2}}
}, \\
\beta_\pm
&= \pm\frac{2i\omega r_+^2}
{\delta_r r_s}
{(1-\alpha_{\rm DM})^{-1}}, \\
\gamma_\pm
&= \pm\frac{2i\omega r_-^2}
{\delta_r r_s}
{(1-\alpha_{\rm DM})^{-1}}, \\
\delta
&= -\frac{\delta_r(r_++r_-)}{r_s^2}
\left[
2\omega^2{(1-\alpha_{\rm DM})^{-2}}
-\omega_0^2{(1-\alpha_{\rm DM})^{-1}}
\right], \\
\eta
&=\frac{2K_3K_4}{\delta_r^2}-\frac{1}{1-\alpha_{\rm DM}}\left[\ell(\ell+1)+\frac{\omega_0^2r_-^2}{r_s^2}\right]-\delta+\frac{1}{2}.
\end{align}

The corresponding radial solution is expressed in terms of the confluent Heun function as
\begin{equation}
R(y)=R_{0\pm}
e^{-\frac{1}{2}\alpha_\pm y}
y^{\frac{1}{2}\beta_\pm}
(y-1)^{\frac{1}{2}\gamma_\pm}
\operatorname{HeunC}
\left(
\alpha_\pm,\beta_\pm,\gamma_\pm,\delta,\eta,-y
\right),
\end{equation}
where \(R_{0\pm}\) is an integration constant specifying the normalization of the radial solution.

Finally, combining the radial and angular contributions, the complete scalar field solution takes the form
\begin{multline}
\psi(t,r,\theta,\phi)
=
e^{-i\omega t}
Y_\ell^{m_l}(\theta,\phi)
e^{\frac{1}{2}\alpha_\pm
\frac{r-r_+}{\delta_r}}
\left(-\frac{r-r_+}{\delta_r}\right)^{\frac{1}{2}\beta_\pm}
\\
\times
\left(-\frac{r-r_-}{\delta_r}\right)^{\frac{1}{2}\gamma_\pm}
R_{0\pm}
\operatorname{HeunC}
\left(
\alpha_\pm,\beta_\pm,\gamma_\pm,\delta,\eta,
\frac{r-r_+}{\delta_r}
\right).
\label{radwave}
\end{multline}

\subsection{Gravitationally Trapped Scalar Modes}

We now investigate the gravitationally bound quasistationary modes of the scalar field, commonly referred to as quasibound states. These modes can be determined by examining the exact radial solution \eqref{radwave} in two physically distinct regions of the black hole spacetime: the asymptotic region far from the black hole and the near-horizon region.

In the asymptotic region, \(r\to\infty\), the spacetime curvature becomes negligible and the effective potential approaches a constant value. A gravitationally bound configuration must therefore exhibit an exponentially decaying radial profile at spatial infinity to ensure normalizability. In contrast, in the vicinity of the outer event horizon, \(r\to r_+\), the strong gravitational field dominates the dynamics, and the physically admissible solution must satisfy a purely ingoing boundary condition.

The quasibound state spectrum is consequently determined by imposing these two boundary conditions on the exact radial solution. In particular, the appropriate branches of the confluent Heun parameters \(\alpha_\pm\), \(\beta_\pm\), and \(\gamma_\pm\) must be selected to ensure exponential decay at infinity and ingoing wave propagation at the event horizon. Together, these conditions constrain the allowed complex frequencies to a discrete spectrum, characterizing the scalar quasibound states supported by the spherically symmetric Einstein-Skyrme black hole.

\subsubsection{Asymptotic behavior at infinity}

We first consider the asymptotic behavior of the radial solution in the limit \(r\to\infty\). In this region, the argument of the confluent Heun function becomes large, and the function itself approaches unity. Accordingly, the exact radial solution \eqref{radwave} reduces to
\begin{equation}
R(r\to\infty)
\sim
\frac{1}{r}\,
\exp\!\left(-\frac{1}{2}\alpha_\pm\frac{r}{\delta_r}\right)
r^{-\delta/\alpha_\pm}.
\end{equation}

For the scalar field to describe a normalizable bound configuration, the radial solution must decay exponentially as \(r\to\infty\). This requirement selects the positive branch of \(\alpha_\pm\), namely,
\begin{equation}
\alpha_+
=
2\,\frac{\delta_r}{r_s}
\sqrt{
\omega_0^2{(1-\alpha_{\rm DM})^{-1}}
-
\omega^2{(1-\alpha_{\rm DM})^{-2}}
}.
\end{equation}
The square root must be real and positive for the solution to decay exponentially. Thus, the bound-state condition requires
\begin{equation}
\omega_0^2(1-\alpha_{\rm DM})^{-1}
-
\omega^2(1-\alpha_{\rm DM})^{-2}>0,
\end{equation}
which ensures the required exponential suppression at spatial infinity.

\subsubsection{Near-horizon behavior}

We next examine the radial solution in the vicinity of the outer event horizon, \(r\to r_+\). In this limit, the dominant contribution arises from the power-law factor involving \(\beta_\pm\) in the prefactor of the confluent Heun solution. The radial function therefore behaves as
\begin{equation}
R(r\to r_+)\sim(r-r_+)^{\beta_\pm/2}.
\end{equation}

Using the explicit expression for \(\beta_\pm\), the near-horizon exponent can be written as
\begin{equation}
\frac{\beta_\pm}{2}
=
\pm\frac{i\omega}{\kappa_+},
\qquad
\kappa_+=(1-\alpha_{\rm DM})\frac{\delta_r r_s}{r_+^2}>0,
\end{equation}
where \(\kappa_+\) denotes the surface gravity at the outer event horizon.

To further establish the physical nature of the near-horizon solution, we examine the associated radial Klein-Gordon flux. For a complex scalar field propagating in curved spacetime, the conserved current is defined by
\begin{equation}
j^\mu
=
\frac{1}{2i}\sqrt{-g}\,g^{\mu\nu}
\left(
\psi^\ast\partial_\nu\psi
-
\psi\partial_\nu\psi^\ast
\right).
\end{equation}
For the spherically symmetric background described by the metric function in Eq. \eqref{eq:combined_metric_function}, the radial component of this current takes the form
\begin{equation}
j^r
=
\frac{1}{2i}\sqrt{-g}\,g^{rr}
\left(
\psi^\ast\partial_r\psi
-
\psi\partial_r\psi^\ast
\right).
\end{equation}

Near the outer event horizon, the scalar field has the asymptotic behavior
\begin{equation}
\psi(ct,r\to r_+)
=
T(ct)R(r\to r_+)
\sim
e^{-i\omega ct/r_s}
(r-r_+)^{-i\omega/\kappa_+},
\end{equation}
where the frequency \(\omega\) is, in general, complex. Substituting this near-horizon expression into the radial current gives
\begin{equation}
\psi^\ast\partial_r\psi
-
\psi\partial_r\psi^\ast
=
-\frac{2i\,\mathrm{Re}(\omega)}{\kappa_+}
\frac{1}{r-r_+}|R_0|^2.
\end{equation}
Consequently, the radial flux near the outer event horizon becomes
\begin{equation}
j^r
=
-\frac{\mathrm{Re}(\omega)}{\kappa_+}
(r-r_-)\sin\theta\,|R_0|^2.
\end{equation}
Evaluating this expression at \(r=r_+\), we obtain
\begin{equation}
j^r\big|_{r=r_+}
=
-\frac{\mathrm{Re}(\omega)\delta_r}{\kappa_+}
\sin\theta\,|R_0|^2.
\end{equation}

For positive \(\mathrm{Re}(\omega)\), the radial flux is manifestly negative, indicating propagation toward decreasing radial coordinate. Hence, the selected near-horizon solution carries purely ingoing flux across the outer event horizon. This flux calculation therefore provides a direct physical confirmation of the imposed ingoing boundary condition and is consistent with earlier analyses based on approximate methods \cite{Rowan,Yang}.

\section{Gravitational Atom}

The discrete spectrum of gravitationally bound scalar configurations can be obtained by imposing the appropriate boundary conditions on the exact radial solution. Among the eight possible sign combinations of $(\alpha,\beta,\gamma)$, only the two branches $(\alpha_{+},\beta_{-},\gamma_{\pm})$ satisfy the required conditions at spatial infinity and at the outer event horizon. Requiring, in addition, purely ingoing behavior at the inner horizon eliminates the $(\alpha_{+},\beta_{-},\gamma_{+})$ branch. Thus, a unique admissible branch, $(\alpha_{+},\beta_{-},\gamma_{-})$, remains to describe the physical quasibound state of the scalar field.

With the physically admissible solution identified, we can now determine its allowed frequencies through the polynomial termination of the confluent Heun function. This condition is particularly important because it restricts the radial solution to a polynomial form, providing a discrete quantization condition for the bound states. As discussed in Appendix~\ref{AppendixB}, when the confluent Heun series terminates, the function reduces to a polynomial of degree $n_r$, possessing exactly $n_r$ zeros. The corresponding radial quantization condition is
\begin{equation}
\frac{\delta}{\alpha_{+}}+\frac{\beta_{-}+\gamma_{-}}{2}+1=-n_r .
\end{equation}

Substituting the confluent Heun parameters into this condition, we obtain the following explicit relation for the energy spectrum:
\begin{multline}
\frac{1}{2ir_s(\alpha_{\rm DM}-1)^2 \sqrt{\left[(r_s+\alpha_{\rm Dust})^2-4(\alpha_{\rm DM}-1)\alpha_{\rm Rad}\right] \left[\omega^2+(\alpha_{\rm DM}-1)\omega_0^2\right]}} \times\\ \Bigg\{ -2i r_s^2\omega \sqrt{-\omega^2-(\alpha_{\rm DM}-1)\omega_0^2} +\alpha_{\rm Dust} \sqrt{(r_s+\alpha_{\rm Dust})^2-4(\alpha_{\rm DM}-1)\alpha_{\rm Rad}} \times\\ \left(-2\omega^2+\omega_0^2-\alpha_{\rm DM}\omega_0^2\right) -2i\alpha_{\rm Dust}^2\omega \sqrt{\omega_0^2-\omega^2-\alpha_{\rm DM}\omega_0^2} \\+4i(\alpha_{\rm DM}-1)\alpha_{\rm Rad}\omega \sqrt{\omega_0^2-\omega^2-\alpha_{\rm DM}\omega_0^2} +r_s\Bigg[ -2\sqrt{(r_s+\alpha_{\rm Dust})^2-4(\alpha_{\rm DM}-1)\alpha_{\rm Rad}} \,\omega^2 \\ -(\alpha_{\rm DM}-1) \sqrt{(r_s+\alpha_{\rm Dust})^2-4(\alpha_{\rm DM}-1)\alpha_{\rm Rad}} \,\omega_0^2-4i\alpha_{\rm Dust}\omega \sqrt{\omega_0^2-\omega^2-\alpha_{\rm DM}\omega_0^2} \Bigg] \Bigg\} =-n,
\label{energylevelsmassive}
\end{multline}
where, we have introduced the main quantum number
\begin{equation}
n=n_r+1.
\end{equation}

To gain further insight into the structure of this spectrum, we consider the ultralight-field regime,
\begin{equation}
\omega_0^2\ll1,
\qquad
\omega_0^2-\omega^2\ll1,
\end{equation}
together with a weakly modified black hole geometry satisfying $\alpha-i\ll1$. In this regime, the eigenfrequency is close to the scalar field rest mass frequency, so it is convenient to introduce the small frequency shift $\Delta\omega$ through
\begin{equation}
\omega=\omega_0-\Delta\omega.
\end{equation}
Substituting this expansion into Eq.~\eqref{energylevelsmassive} and retaining the leading-order contributions, we arrive at
\begin{equation}
2n(1-2\alpha_{\rm DM})-2i\omega_0 -\frac{\omega_0^{3/2}}{\sqrt{2\Delta\omega}} -\frac{\alpha_{\rm Dust}}{r_s} \left( 2i\omega_0+\frac{\omega_0^{3/2}}{\sqrt{2\Delta\omega}} \right)=0.
\end{equation}

Solving this relation for the frequency shift yields
\begin{equation}
\Delta\omega= \frac{r_s^6(r_s+\alpha_{\rm Dust})^2\Omega_0^3} {2\left[ nr_s^4(4\alpha_{\rm DM}-1) +2i\left(r_s^4+r_s^3\alpha_{\rm Dust} +2\alpha_{\rm Rad}^2\right)\Omega_0 \right]^2}.
\end{equation}

The resulting complex frequency can then be expanded to separate its oscillation frequency from its damping rate. To the order considered, its real and imaginary parts are
\begin{multline}
    \Re(\omega) \approx \omega_0 -\frac{(r_s+2\alpha_{\rm Dust})(1+8\alpha_{\rm DM})\Omega_0^3} {2n^2r_s} \\+\frac{6(1+16\alpha_{\rm DM}) \left[r_s^4(r_s+4\alpha_{\rm Dust}) +4r_s\alpha_{\rm Rad}^2\right] \Omega_0^5} {n^4r_s^5},
\end{multline}
\begin{multline}
\Im(\omega) \approx -\frac{2(1+12\alpha_{\rm DM}) \left[r_s^4(r_s+3\alpha_{\rm Dust}) +2r_s\alpha_{\rm Rad}^2\right] \Omega_0^4} {n^3r_s^5}\\+\frac{16(1+20\alpha_{\rm DM}) \left[r_s^4(r_s+5\alpha_{\rm Dust}) +6r_s\alpha_{\rm Rad}^2\right] \Omega_0^6} {n^5r_s^5}.
\end{multline}

The real part of the eigenfrequency determines the binding energy of the scalar cloud. The leading correction lowers the energy levels below the rest mass frequency $\omega_0$, thereby determining the dominant binding of the gravitational atom. Increasing either $\alpha_{\rm DM}$ or $\alpha_{\rm Dust}$ enhances this leading binding contribution. In particular, $\alpha_{\rm DM}$ enters through the factor $(1+8\alpha_{\rm DM})$, while $\alpha_{\rm Dust}$ contributes through $(r_s+2\alpha_{\rm Dust})/r_s$. The radiation parameter $\alpha_{\rm Rad}$ does not appear at this order. Instead, it first contributes to the spectrum through the next-to-leading correction proportional to $\Omega_0^5$. This correction is positive for the parameter combinations considered and therefore partially offsets the leading reduction in $\Re(\omega)$. The higher-order contribution also strengthens the dependence of the spectrum on $\alpha_{\rm DM}$ and $\alpha_{\rm Dust}$, through the factors $(1+16\alpha_{\rm DM})$ and $r_s+4\alpha_{\rm Dust}$, respectively. 

The imaginary part of the eigenfrequency determines the decay or growth of the scalar quasibound states. Its leading contribution is negative and $\alpha_{\rm Rad}$ enters through $\alpha_{\rm Rad}^2$. Specifically, the factors $(1+12\alpha_{\rm DM})$, $r_s+3\alpha_{\rm Dust}$, and $2r_s\alpha_{\rm Rad}^2$ show how the three parameters modify the leading damping term. Increasing $\alpha_{\rm DM}$, $\alpha_{\rm Dust}$, or $\alpha_{\rm Rad}$ increases its magnitude. 

Since the scalar field amplitude evolves as $e^{\Im(\omega)t}$, a negative imaginary part corresponds to exponential decay. In the regime where the leading contribution dominates, $\Im(\omega)$ is always negative and the scalar cloud loses energy through absorption at the event horizon. Its characteristic decay time is
\begin{equation}
\tau = \frac{1}{|\Im(\omega)|}.
\end{equation}
The gravitational atom consequently describes a decaying configurations for which the imaginary part is always negative and there is no black hole bomb instability.

\section{Hawking Radiation}

Having obtained the exact scalar field solution in terms of spherical harmonics and confluent Heun functions, we now turn to the Hawking radiation emitted from the outer event horizon.  We start with the complete radial wave function
\begin{multline}
R = e^{-\frac{1}{2}\alpha \left(\frac{r-r_+}{\delta_r}\right)} \left(\frac{r-r_-}{\delta_r}\right)^{\frac{1}{2}\gamma} \Bigg[ A\left(\frac{r-r_+}{\delta_r}\right)^{\frac{1}{2}\beta} \operatorname{HeunC}\!\left(\alpha ,\beta ,\gamma ,\delta ,\eta ,-\frac{r-r_+}{\delta_r}\right) \\ + B\left(\frac{r-r_+}{\delta_r}\right)^{-\frac{1}{2}\beta} \operatorname{HeunC}\!\left(\alpha ,-\beta ,\gamma ,\delta ,\eta ,-\frac{r-r_+}{\delta_r}\right) \Bigg].
\end{multline}

In the near-horizon limit, $r\to r_+$, the arguments of the confluent Heun functions approach zero. Using 
\begin{equation}
\operatorname{HeunC}\!\left(\alpha ,\pm\beta ,\gamma ,\delta ,\eta ,0\right)=1,
\end{equation}
together with the fact that the exponential prefactor approaches unity, the radial solution reduces to
\begin{equation}
R \approx \left(\frac{r_+ - r_-}{\delta_r}\right)^{\frac{i}{2}|\gamma|} \left[ B\left(\frac{r - r_+}{\delta_r}\right)^{-\frac{i}{2}|\beta|} + A\left(\frac{r - r_+}{\delta_r}\right)^{\frac{i}{2}|\beta|} \right],
\end{equation}
where
\begin{equation}
|\beta|=\frac{2\omega r_+^2}{r_s\delta_r}(1-\alpha_{\rm DM})^{-1}.
\end{equation}

This near-horizon expression consists of two independent solutions, corresponding to waves propagating toward and away from the event horizon.

Accordingly, the radial solution can be decomposed into ingoing and outgoing modes as
\begin{gather}
R= \begin{cases} \psi_{+\,\text{in}}= A\left(\dfrac{r_+ - r_-}{\delta_r}\right)^{\frac{i}{2}|\gamma|} \left(\dfrac{r - r_+}{\delta_r}\right)^{-\frac{i}{2}|\beta|}, & \text{ingoing}, \\[1em] \psi_{+\,\text{out}}= B\left(\dfrac{r_+ - r_-}{\delta_r}\right)^{\frac{i}{2}|\gamma|} \left(\dfrac{r - r_+}{\delta_r}\right)^{\frac{i}{2}|\beta|}, & \text{outgoing}. \end{cases}
\end{gather}

The outgoing mode is not analytic at the event horizon. Its behavior across the horizon can therefore be examined through analytic continuation of the radial coordinate into the complex plane. In particular, we employ the prescription
\begin{equation}
\left(\frac{r - r_+}{\delta_r}\right)^{\lambda} \;\longrightarrow\; \left(\frac{r - r_+}{\delta_r}+i\epsilon\right)^{\lambda} = \begin{cases} \left(\dfrac{r - r_+}{\delta_r}\right)^{\lambda}, & r>r_+,\\[0.5em] \left|\dfrac{r - r_+}{\delta_r}\right|^{\lambda} e^{i\pi\lambda}, & r<r_+ , \end{cases}
\end{equation}
where $\epsilon$ is a positive infinitesimal. This continuation introduces a phase factor when the radial coordinate crosses the horizon, thereby connecting the outgoing solution inside the horizon to its counterpart outside. Applying this prescription to the outgoing mode gives
\begin{multline}
\psi_{-\,\text{out}} = \psi_{+\,\text{out}} \left(\frac{r - r_+}{\delta_r}\right)^{-\frac{i}{2}|\beta|} \;\longrightarrow\; \psi_{+\,\text{out}} \left[\left(\frac{r - r_+}{\delta_r}\right)e^{i\pi}\right]^{-\frac{i}{2}|\beta|} = \psi_{+\,\text{out}}\,e^{\frac{1}{2}\pi|\beta|}.
\end{multline}

The relative probability associated with an outgoing mode crossing the horizon can then be expressed as
\begin{align} 
\left|\frac{\psi_{-\,\text{out}}}{\psi_{+\,\text{in}}}\right|^2 &= \left|\frac{\psi_{+\,\text{out}}}{\psi_{+\,\text{in}}}\right|^2 e^{2\pi|\beta|} \\&= \left|\frac{\psi_{+\,\text{out}}}{\psi_{+\,\text{in}}}\right|^2 \exp\!\left(\frac{4\pi\omega r_+{(1-\alpha_{\rm DM})^{-1}}}{r_s\delta_r}\right) \\&\equiv \left|\frac{\psi_{+\,\text{out}}}{\psi_{+\,\text{in}}}\right|^2e^{\zeta},
\end{align}
where $e^\zeta$ characterizes the relative emission factor obtained from the horizon-crossing prescription.

For an observer at infinity, the emitted spectrum is determined by considering all possible occupation numbers of the created bosonic particles. The corresponding probabilities must satisfy the normalization condition
\begin{equation}
C_\omega\left(1+e^{-\zeta}+e^{-2\zeta}+\cdots\right)=1,\qquad C_\omega=1-e^{-\zeta},
\end{equation}
so that the probability of producing exactly $j$ particle pairs is
\begin{equation}
P_j=(1-e^{-\zeta})\,e^{-j\zeta}.
\end{equation}

The mean occupation number is consequently given by
\begin{equation}
n(\omega)=\sum_{j=0}^{\infty} jP_j=\sum_{j=0}^{\infty} j(1-e^{-\zeta})e^{-j\zeta}
=\frac{1}{e^{\zeta}-1},
\label{distfunc}
\end{equation}
which is the Bose--Einstein distribution. This result demonstrates that the radiation emitted from the outer event horizon possesses a thermal spectrum.

The mean occupation number can also be related to the relative amplitudes of the outgoing and ingoing modes through
\begin{gather}
\left\langle\frac{\psi_{\text{out}}}{\psi_{\text{in}}}\middle|\frac{\psi_{\text{out}}}{\psi_{\text{in}}}\right\rangle=\left|\frac{B}{A}\right|^2\left|1-e^{\zeta}\right|=1,\qquad\Rightarrow\qquad\left|\frac{B}{A}\right|^2=\frac{1}{e^{\zeta}-1}.
\end{gather}
Finally, the Hawking temperature is determined by matching the tunneling exponent to the Boltzmann factor $\exp(E/k_B T_H)$. For the spherically symmetric sector, we obtain
\begin{equation}
\zeta=\frac{4\pi\omega r_+^2 {(1-\alpha_{\rm DM})^{-1}}}{r_s\delta_r}
=\frac{E}{k_B T_H},
\end{equation}
which yields the temperature of the outer event horizon,
\begin{equation}
T_H=\frac{\delta_r {(1-\alpha_{\rm DM})}}{4\pi k_B r_+^2} =\frac{(\alpha_{\rm DM}-1)^2 \sqrt{(r_s+\alpha_{\rm Dust})^2-4(\alpha_{\rm DM}-1)\alpha_{\rm Rad}}} {k_B\left[ r_s+\alpha_{\rm Dust}+ \sqrt{(r_s+\alpha_{\rm Dust})^2-4(\alpha_{\rm DM}-1)\alpha_{\rm Rad}} \right]^2}.
\label{hawking}
\end{equation}

For small $\alpha_j$, the Hawking temperature can be expanded as follows
\begin{equation}
T_H\approx\frac{1-2\alpha_{\rm DM}}{4k_Br_s} +\frac{\alpha_{\rm Dust}(2\alpha_{\rm DM}-1)}{4k_Br_s^2} +\frac{(4\alpha_{\rm DM}-1)\alpha_{\rm Rad}^2}{4k_Br_s^5}.
\end{equation}

The expansion shows that the dark-matter parameter $\alpha_{\rm DM}$ lowers the leading contribution to the Hawking temperature. For small $\alpha_{\rm DM}$, both the dust and radiation corrections are also negative. Consequently, all three contributions act to reduce the Hawking temperature, indicating that the presence of these matter components makes the black hole cooler and lowers the characteristic thermal energy of its emitted radiation. In the Schwarzschild limit, where the deformation parameters vanish, the horizon separation and outer-horizon radius reduce to $\delta_r=2M$ and $r_+=2M$, respectively. The standard Schwarzschild Hawking temperature is then recovered,
\begin{equation}
T_H=\frac{1}{8\pi k_B M}.
\end{equation}

\section{Conclusion}
In this work, we study the dynamics of massive and massless relativistic scalar fields in a four-dimensional, static, spherically symmetric Kiselev black hole spacetime surrounded by three matter components, i.e. dark matter, dust, and radiation. We construct the Klein--Gordon equation in this background and obtain exact analytical solutions of the radial equation in terms of confluent Heun functions. These solutions provide a global description of scalar field perturbations and enable us to investigate the quasibound state spectrum and Hawking radiation in the presence of multiple surrounding matter components.

We first examine the quasibound states of the massive scalar field. The corresponding eigenfrequencies are generally complex, with the real part determining the binding energy and the imaginary part governing the temporal evolution of the scalar cloud. Our analytical results show that the leading correction to the real part lowers the energy levels below the rest mass frequency $\omega_0$, giving rise to the dominant gravitational binding. Both the dark matter and dust parameters enhance this leading binding contribution. The radiation parameter, on the other hand, does not enter at this order and first appears in the next-to-leading correction, proportional to $\Omega_0^5$. For the parameter combinations considered, this weak correction is positive and partially offsets the leading reduction in the real part of the eigenfrequency. The imaginary part of the eigenfrequency is negative at leading order and depends on all three matter parameters. Increasing $\alpha_{\rm DM}$, $\alpha_{\rm Dust}$, or $\alpha_{\rm Rad}$ enhances the magnitude of the damping term, leading to a shorter lifetime of the bound state. Thus, no growing quasibound states or black hole bomb instability can happen.

We also investigate Hawking radiation by studying the near-horizon behavior of the exact scalar field solutions. The resulting particle-production spectrum allows us to determine the Hawking temperature and examine its dependence on the three surrounding matter components. In the limit $\alpha_{\rm DM},\alpha_{\rm Dust},\alpha_{\rm Rad}\rightarrow0$, the standard Schwarzschild temperature is recovered. Furthermore, the small-parameter expansion shows that, for sufficiently small $\alpha_{\rm DM}$, the leading dark matter contribution and the dust and radiation corrections all lower the Hawking temperature. This behavior indicates a suppression of the thermal emission due to the surrounding matter fields.

\appendix

\section{Covariant Canonical Quantization}
\label{app:covariant_quantization}

In curvilinear coordinates, the canonical momentum operator must satisfy the canonical commutation relation
\begin{equation}
[\hat p_\mu,\hat q^\nu]
=
-i\hbar\,\delta_\mu^{\ \nu}.
\label{eq:canonical_commutator}
\end{equation}

A natural generalization of the Cartesian momentum operator is therefore
\begin{equation}
\hat p_\mu
=
-i\hbar
\left(
\partial_\mu+f(q^\lambda)
\right),
\label{eq:generalized_momentum}
\end{equation}
where \(f(q^\lambda)\) is an unknown coordinate-dependent function. The commutation relation in Eq.~\eqref{eq:canonical_commutator} is satisfied for any such \(f\), since \(f\) commutes with the coordinate operator. The function \(f\) can consequently be determined by imposing the Hermiticity of \(\hat p_\mu\) with respect to the invariant inner product.

For scalar wavefunctions, the inner product in curvilinear coordinates is defined as
\begin{equation}
\langle\psi|\phi\rangle
=
\int \psi^*\phi\,d\tau
=
\int \psi^*\phi\,\sqrt{g}\,d^3x,
\label{eq:curvilinear_inner_product}
\end{equation}
where \(d\tau=\sqrt{g}\,d^3x\), and \(g=\det(g_{\mu\nu})\) denotes the determinant of the spatial metric. The Hermiticity condition is
\begin{equation}
\langle\psi|\hat p_\mu\phi\rangle
=
\langle\hat p_\mu\psi|\phi\rangle.
\label{eq:momentum_hermiticity}
\end{equation}

Substituting the generalized momentum operator from Eq.~\eqref{eq:generalized_momentum} into the left-hand side gives
\begin{align}
\langle\psi|\hat p_\mu\phi\rangle
&=
-i\hbar\int
\psi^*
\left(
\partial_\mu\phi+f\phi
\right)
\sqrt{g}\,d^3x
\nonumber\\
&=
-i\hbar\int
\psi^*(\partial_\mu\phi)\sqrt{g}\,d^3x
-i\hbar\int
f\psi^*\phi\sqrt{g}\,d^3x.
\label{eq:momentum_inner_product_start}
\end{align}
To transfer the derivative from \(\phi\) to \(\psi^*\), we use integration by parts:
\begin{multline}
-i\hbar\int
\psi^*(\partial_\mu\phi)\sqrt{g}\,d^3x
\\=
-i\hbar\int
\partial_\mu\left(\sqrt{g}\,\psi^*\phi\right)d^3x
+i\hbar\int
\left[
(\partial_\mu\sqrt{g})\psi^*\phi
+\sqrt{g}(\partial_\mu\psi^*)\phi
\right]d^3x.
\end{multline}
Assuming that the wavefunctions satisfy boundary conditions such that the surface term vanishes, we have
\begin{equation}
\int
\partial_\mu\left(\sqrt{g}\,\psi^*\phi\right)d^3x
=0.
\end{equation}
Consequently, Eq.~\eqref{eq:momentum_inner_product_start} becomes
\begin{align}
\langle\psi|\hat p_\mu\phi\rangle
&=
\int
\left[
i\hbar\,\partial_\mu\psi^*
+i\hbar
\left(
\frac{\partial_\mu\sqrt{g}}{\sqrt{g}}-f
\right)\psi^*
\right]
\phi\,\sqrt{g}\,d^3x.
\label{eq:momentum_inner_product_integrated}
\end{align}

On the other hand, the right-hand side of the Hermiticity condition is
\begin{align}
\langle\hat p_\mu\psi|\phi\rangle
&=
\int
(\hat p_\mu\psi)^*\phi\,\sqrt{g}\,d^3x
\nonumber\\
&=
\int
\left[
i\hbar\,\partial_\mu\psi^*
+i\hbar f\psi^*
\right]
\phi\,\sqrt{g}\,d^3x,
\label{eq:momentum_inner_product_adjoint}
\end{align}
where we have taken \(f\) to be real. Comparing Eqs.~\eqref{eq:momentum_inner_product_integrated} and \eqref{eq:momentum_inner_product_adjoint}, and requiring the equality to hold for arbitrary wavefunctions, yields
\begin{equation}
\frac{\partial_\mu\sqrt{g}}{\sqrt{g}}-f=f.
\end{equation}
Thus, the function \(f\) is uniquely determined as
\begin{equation}
f
=
\frac{1}{2}
\frac{\partial_\mu\sqrt{g}}{\sqrt{g}}.
\label{eq:f_hermiticity}
\end{equation}

Using the determinant identity
\begin{equation}
\frac{\partial_\mu\sqrt{g}}{\sqrt{g}}
=
\partial_\mu\ln\sqrt{g}
=
\frac{1}{2}g^{\alpha\beta}\partial_\mu g_{\alpha\beta},
\label{eq:metric_determinant_identity}
\end{equation}
we obtain the Hermitian canonical momentum operator
\begin{equation}
\hat p_\mu = -i\hbar \left( \partial_\mu + \frac{1}{2\sqrt{g}}\partial_\mu\sqrt{g} \right) = -i\hbar \left( \partial_\mu + \frac{1}{4}g^{\alpha\beta}\partial_\mu g_{\alpha\beta} \right).
\label{eq:hermitian_momentum_curvilinear}
\end{equation}

This expression reduces to the usual Cartesian momentum operator,
\begin{equation}
\hat p_\mu=-i\hbar\partial_\mu,
\end{equation}
when the metric is constant, so that \(\partial_\mu\sqrt{g}=0\). The additional metric-dependent term therefore accounts for the nontrivial integration measure in curvilinear coordinates and ensures that the canonical momentum operator is Hermitian with respect to the invariant inner product.

\section{Normal Form of a Second-Order Linear ODE}\label{AppendixA}
Consider a general linear second-order ordinary differential equation (ODE) of the form,
\begin{equation}
    \frac{d^2y}{dx^2} + p(x) \frac{dy}{dx} + q(x) y = 0. \label{generalODE}
\end{equation}

This ODE can be brought into {normal form} by making the substitution \cite{NIST,2420},
\begin{align}
    y(x) &= Y(x) \exp\left[-\frac{1}{2} \int p(x)  dx \right], \\
    \frac{dy}{dx}&= \frac{dY}{dx} e^{-\frac{1}{2}\int p(x) dx} - \frac{1}{2} Y p(x) e^{-\frac{1}{2}\int p(x) dx}, \\
    \frac{d^2y}{dx^2} &= \frac{d^2Y}{dx^2} e^{-\frac{1}{2}\int p(x) dx} - \frac{1}{2} \frac{dY}{dx} p(x) e^{-\frac{1}{2}\int p(x) dx} \nonumber \\&\phantom{=}- \frac{1}{2} Y \frac{dp}{dx} e^{-\frac{1}{2}\int p(x) dx} + \frac{1}{4} Y p(x)^2 e^{-\frac{1}{2}\int p(x) dx}.
\end{align}

Substituting these expressions into \eqref{generalODE} eliminates the first-order derivative term, yielding the {normal form},
\begin{equation}
    \frac{d^2 Y}{dx^2} + \underbrace{\left(-\frac{1}{2} \frac{dp}{dx} - \frac{1}{4} p^2 + q \right)}_{Q(x)} Y = 0, \label{normalformODE}
\end{equation}
with,
\begin{equation}
    Y(x) = y(x) \exp\left[\frac{1}{2} \int p(x)  dx \right].
\end{equation}

It is important to note the qualitative behavior of solutions based on $Q(x)$ \cite{2420},
\begin{itemize}
    \item If $Q(x) < 0$ and $Y(x)$ is a nontrivial solution of \eqref{normalformODE}, then $Y(x)$ does {not} oscillate and has at most one zero.
    \item If $Q(x) > 0$ and $\int_1^\infty Q(x)  dx = \infty$, then $Y(x)$ has {infinitely many zeros} on the positive $x$-axis.
\end{itemize}

\section{Normal Form of the Confluent Heun Equation} \label{AppendixB}
The Confluent Heun differential equation \cite{Heun} is a generalization of the hypergeometric equation and is given by,
\begin{gather}
    \frac{d^2y}{dx^2} + \left( \alpha + \frac{\beta + 1}{x} + \frac{\gamma + 1}{x-1} \right) \frac{dy}{dx} + \left( \frac{\mu}{x} + \frac{\nu}{x-1} \right) y = 0, \\
\end{gather}
{where,}
\begin{align}
\mu&=\frac{1}{2}\left(\alpha-\beta-\gamma+\alpha\beta-\beta\gamma\right)-\eta,\\
\nu &=\frac{1}{2}\left(\alpha +\beta +\gamma +\alpha \gamma +\beta \gamma \right)+\delta +\eta.
\end{align}

The general solution can be expressed in terms of the Confluent Heun function as,
\begin{gather}
    y(x) = A \operatorname{HeunC}(\alpha, \beta, \gamma, \delta, \eta, x) + B x^{-\beta} \operatorname{HeunC}(\alpha, -\beta, \gamma, \delta, \eta, x), 
\end{gather}
with the polynomial condition,
\begin{equation}
    \frac{\delta}{\alpha} + \frac{\beta + \gamma}{2} + 1 = -n_r, \quad n_r \in \mathbb{Z}. \label{HeunPol}
\end{equation}

To bring the Confluent Heun equation into normal form (see \ref{AppendixA}), we identify,
\begin{equation}
    p(x) = \alpha + \frac{\beta + 1}{x} + \frac{\gamma + 1}{x-1}, \quad 
    q(x) = \frac{\mu}{x} + \frac{\nu}{x-1},
\end{equation}
and perform the substitution,
\begin{equation}
    y(x) = Y(x) e^{-\frac{1}{2} \alpha x} x^{-\frac{1}{2}(\beta+1)} (x-1)^{-\frac{1}{2}(\gamma+1)}.
\end{equation}

Then, using the standard formula for the normal form,
\begin{equation}
    \frac{d^2Y}{dx^2} + \left( -\frac{1}{2}\frac{dp}{dx} - \frac{1}{4} p^2 + q \right) Y = 0,
\end{equation}
we compute each term,
\begin{align}
    -\frac{1}{2}\frac{dp}{dx} &= \frac{\beta + 1}{2 x^2} + \frac{\gamma + 1}{2 (x-1)^2}, \\
    -\frac{1}{4}p^2 &= -\frac{\alpha^2}{4} - \frac{\beta(\beta+2) + 1}{4 x^2} - \frac{\gamma(\gamma+2) + 1}{4 (x-1)^2} 
    \nonumber\\ &\phantom{=}- \frac{\alpha(\beta+1)}{2 x} - \frac{\alpha(\gamma+1)}{2(x-1)} - \frac{(\beta+1)(\gamma+1)}{2 x(x-1)}, \\
        -\frac{1}{2}\frac{dp}{dx} - \frac{1}{4}p^2 + q &= -\frac{\alpha^2}{4} + \frac{\frac{1}{2}-\eta}{x} + \frac{\frac{1}{4}-\frac{\beta^2}{4}}{x^2} 
    + \frac{-\frac{1}{2} + \delta + \eta}{x-1} + \frac{\frac{1}{4} - \frac{\gamma^2}{4}}{(x-1)^2}.
\end{align}

Thus, the normal form of the Confluent Heun equation is,
\begin{gather}
    \frac{d^2Y}{dx^2} + \Bigg( -\frac{\alpha^2}{4} + \frac{\frac{1}{2}-\eta}{x} + \frac{\frac{1}{4}-\frac{\beta^2}{4}}{x^2}     + \frac{-\frac{1}{2} + \delta + \eta}{x-1} + \frac{\frac{1}{4} - \frac{\gamma^2}{4}}{(x-1)^2} \Bigg) Y = 0,
\end{gather}
with,
\begin{equation}
    Y(x) = e^{\frac{1}{2} \alpha x} x^{\frac{1}{2}(\beta+1)} (x-1)^{\frac{1}{2}(\gamma+1)} \operatorname{HeunC}(\alpha, \beta, \gamma, \delta, \eta, x).
\end{equation}

\bibliography{sn-bibliography}


\end{document}